# Population Analysis Based on Differential Charge Density

**Byeong June Min**

***Department of Physics, Daegu University, Kyungsan 712-714, Korea***

We carry out population analysis by considering the differential charge density [1] of a molecule, defined by $\rho_{diff}(\vec{r})=\rho(\vec{r})-\sum\rho_{atom}(\vec{r})$, where the total charge density $\rho(\vec{r})$ and the atomic charge density $\rho_{atom}(\vec{r})$ are all calculated from plane-wave basis calculations under the same condition. The differential charge density is then attributed to individual atoms via stockholder’s algorithm using Gaussian functions centered at each atomic position. The results are comparable to the Hirshfeld analysis results. We conclude there is not much room for improvement from Hirshfeld results.

Email: bjmin@daegu.ac.kr

# I. Introduction

Population analysis aims to provide an intuitive understanding of the charge transfer in condensed matter, mainly via the core concept of atomic partial charge. There can be many ways to calculate atomic partial charge, depending on the definition. How to partition delocalized electrons to individual atoms is not a problem that can be answered uniquely. However, when one definition is adopted, it is essential that the atomic partial charge be determined consistently without dependence on the choice of basis set, and without complications of convergence. Early efforts by Mulliken [2] suffer in these respects.

Mulliken used linear combination of atomic orbitals to calculate molecular electronic wavefunctions. The diagonal elements of the overlap matrix were assigned to the individual atom, and the off-diagonal elements were divided equally between the overlapping atoms. Mulliken charges are known to depend sensitively on the choice of local basis functions and sometimes produce unreasonable values [3].

Plane-wave basis calculations have good convergence characteristics, but the delocalized wavefunction needs to be processed to extract atomic properties. Seagall et. al. [3] opted to project plane-wave calculation results onto atomic orbitals to mimic Mulliken’s approach. They calculated Mulliken charges of atoms in bulk crystals, such as NaCl and GaAs. Their atomic charge results depended sensitively on the choice of local orbitals that were used to construct the projection operator.

Hirshfeld charge analysis [4] refines the way the charge density is divided and assigned to an atom. It utilizes the charge densities of isolated neutral atoms to calculate the weight given to an atom. Hirshfeld analysis results are less sensitive to the choice of basis functions. Often, it is said to underestimate the atomic charge and produce smaller dipole moment. What it really means is that the atomic charge is smaller than what is expected from the dipole moment and the internuclear distance.

We use differential charge density method [1] in a modification of the Hirshfeld approach. Instead of working with the total charge density, we consider differential charge density $\rho_{diff}(\vec{r})=\rho(\vec{r}) - \sum \rho_{atom}(\vec{r})$. The pro-molecular charge density, $\sum \rho_{atom}(\vec{r})$, is constructed by performing self-consistent calculation for each atom alone in the unit cell, maintaining the same periodic boundary condition, etc., and repeating the calculation for all the basis atoms in the unit cell, and then adding up the charge density.

In the Hirshfeld method, the total charge density is partitioned to each atom following the stockholder’s algorithm. The share for an atom A, $w_A$, is given by $w_A = \rho_A(\vec{r}) / \sum \rho_{atom}(\vec{r})$. The charge density of neutral isolated atom is used in two different purposes: (1) to measure the charge transfer as the chemical bonding is introduced and (2) to localize the charge transfer for partitioning. We attempt to separate these two steps by (1) partitioning the differential charge density instead of the total charge density, and then (2) using a Gaussian function for stockholder partitioning.

Despite these changes, our fractional charges are close to Hirshfeld charges. Because differential charge density method predicts correct dipole moment, any shortcomings in the fractional atomic charge must come from the partitioning scheme. Yet we find the fractional atomic charge not very sensitive to the weight function used in the partitioning. Our conclusion is that there is not much room for an “improvement” from Hirshfeld analysis. Fractional atomic charge is a vague concept that cannot be expected to harmoniously match other physical variables such as dipole moment.

## II. Calculation

We have used ABINIT package [5] for the present calculation with periodic boundary condition and gamma point sampling. Norm-conserving pseudopotentials [6] were used. Plane wave energy cutoff of 1200eV is used. The cubic box dimension was chosen as 13.2 Å. The total-energy converges within 1meV . Exchange correlation energy was described by the Perdew-Burke-Ernzerhof parameterization within the generalized gradient approximation (PBE-GGA) [7].

Self-consistency cycles were repeated until the difference of the total energy becomes smaller than $2.7 \times 10^{-6}$eV, twice in a row. The system was relaxed until the average force on the atoms becomes smaller than $2.3 \times 10^{-3}\ \mathrm{eV}/A$ by Broyden-Fletcher-Goldfarb-Shanno (BFGS) minimization scheme [8].

## III. Results and Discussion

First, we investigate hydrogen fluoride (HF) molecule. The differential charge density profile is shown Figure 1 with an isovalue of 0.01 $e/Å^3$. The differential charge density profile is full of structures that exhibit hybridization of atomic orbitals. It is remarkable that there is no similarity with Bader atomic basin [9]. HF is more than the familiar two spheres conjoined together in the middle.

Hirshfeld analysis yields $\delta = 0.206e$, defined as $\mathrm{H}^{+\delta}\mathrm{F}^{-\delta}$. We opt to use a Gaussian function $exp - \left(\frac{r}{0.5r_{nn}}\right)^2$ for stockholder algorithm, where $r_{nn}$ is the nearest neighbor distance. It is possible to use different Gaussian functions for H and F accounting for their size difference, but the results remain basically unchanged. We obtain $\delta = 0.213e$, close to Hirshfeld charge. The partitioned charge densities are shown in Figure 2 (for H) and Figure 3 (for F). The total positive/negative charge counted from the differential charge density amounts to $\pm 0.362e$. Both H and F have positively and negatively charged basins around them. Therefore, $\pm 0.362e$ is the maximum and zero the minimum for the population analysis. We may exploit this and even adjust the coefficient of Gaussian function to obtain the largest fractional charge. However, $\delta = 0.213e$ was the largest we could obtain for HF. Hence, we will use the Gaussian function $exp - \left(\frac{r}{0.5r_{nn}}\right)^2$ throughout this study.

Often, it is said that Hirshfeld method produces smaller atomic charges. That is a misleading statement, because it assumes Hirshfeld charge can be close to (dipole moment) / (internuclear distance), which will be $\delta = 0.400e$ for HF. That corresponds to all the positive/negative differential charges at the internuclear distance. As we can see from Figure 1, it is impossible to separate all the positive charges up from negative charges. Thus, there is not much room for an “improvement” of Hirshfeld charge.

Next, we consider carbon monoxide (CO) molecule. CO is a difficult test because its dipole moment points to O, contradicting the electronegativity arguments. In our differential charge density calculation, CO has a small dipole moment of 0.22 D toward O atom, twice the experimental value of 0.11 D.

Study of Hirshfeld analysis on CO molecule is not well documented, not because it is difficult, but because it is all too easy to be calculated and thus not merits a publication. There exists abundance of quantum chemistry software that includes Hirshfeld module. In many quantum chemistry tutorials on the internet, Hirshfeld study of CO is often discussed, C is positively charged in accordance with the electronegativity arguments [10]. In the ABINIT package, we find the Hirshfeld charge $\delta = 0.061e$, defined as $\mathrm{C}^{+\delta}\mathrm{O}^{-\delta}$.

Differential charge density method yields $\delta = 0.044e$, comparable to conventional Hirshfeld charge. In the stockholder’s algorithm, we divide the charge density on the 3-dimensional grid $\vec{r}$ according to the ratio $exp-\left(\frac{\vec{r}-\vec{r}_C}{0.5r_{nn}}\right)^2 : exp-\left(\frac{\vec{r}-\vec{r}_O}{0.5r_{nn}}\right)^2$. This will divide the total charge density into two groups: the C-partition and the O-partition. Each partition has small total charge. Within each partition, there exist pockets of positive differential charge and negative differential charge. Dipole moments of C-partition and O-partition are 0.213 D and 0.004 D, respectively, with the C atom negatively charged. The sum, 0.217 D, is the dipole moment of CO, approximately twice the 0.11 D from experiment. It comes mostly from within the C-partition. This is quite a demonstration of the reason why the Hirshfeld charges at the nucleic positions alone cannot account for the dipole moment. Again, the convoluted profile of the differential charge density suggests impracticality of an effort to improve Hirshfeld charges for a better synchronization with the dipole moment.

We proceeded to test LiF, $H_2O$, and $NO_2$. We obtained $\delta = 0.465e$ for LiF, $\delta = 0.142e$ for $H_2O$, and $\delta = 0.083e$ for $NO_2$. Hirshfeld populations were $\delta = 0.566e$ for LiF, $\delta = 0.151e$ for $H_2O$, and $\delta = 0.080e$ for $NO_2$. Differential charge density method results are close to the conventional Hirshfeld analysis results.

To summarize, we modified Hirshfeld charge analysis so that the all-electron charge density of a single isolated atom is not needed. We opted to use a Gaussian function with a width corresponding to half of the nearest neighbor distance as the stockholder’s partitioning function. Our results are very close to Hirshfeld results although the construction is different. We investigated the charge distribution inside the partitions and found that the dipole moment of CO is almost solely contributed from one partition. From these results, we conclude that there is not much room for further improvement for the Hirshfeld population analysis.

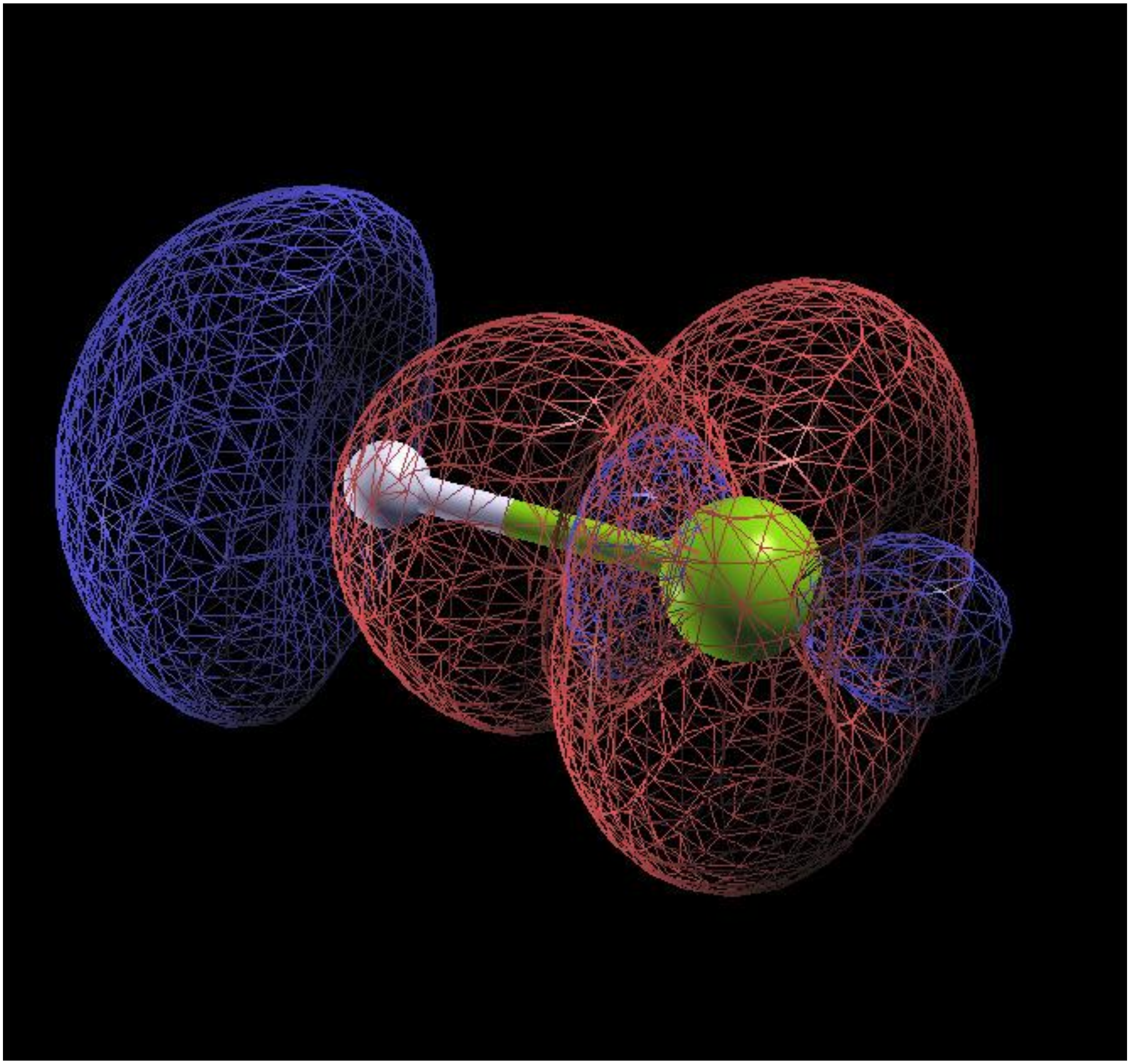

Fig. 1.

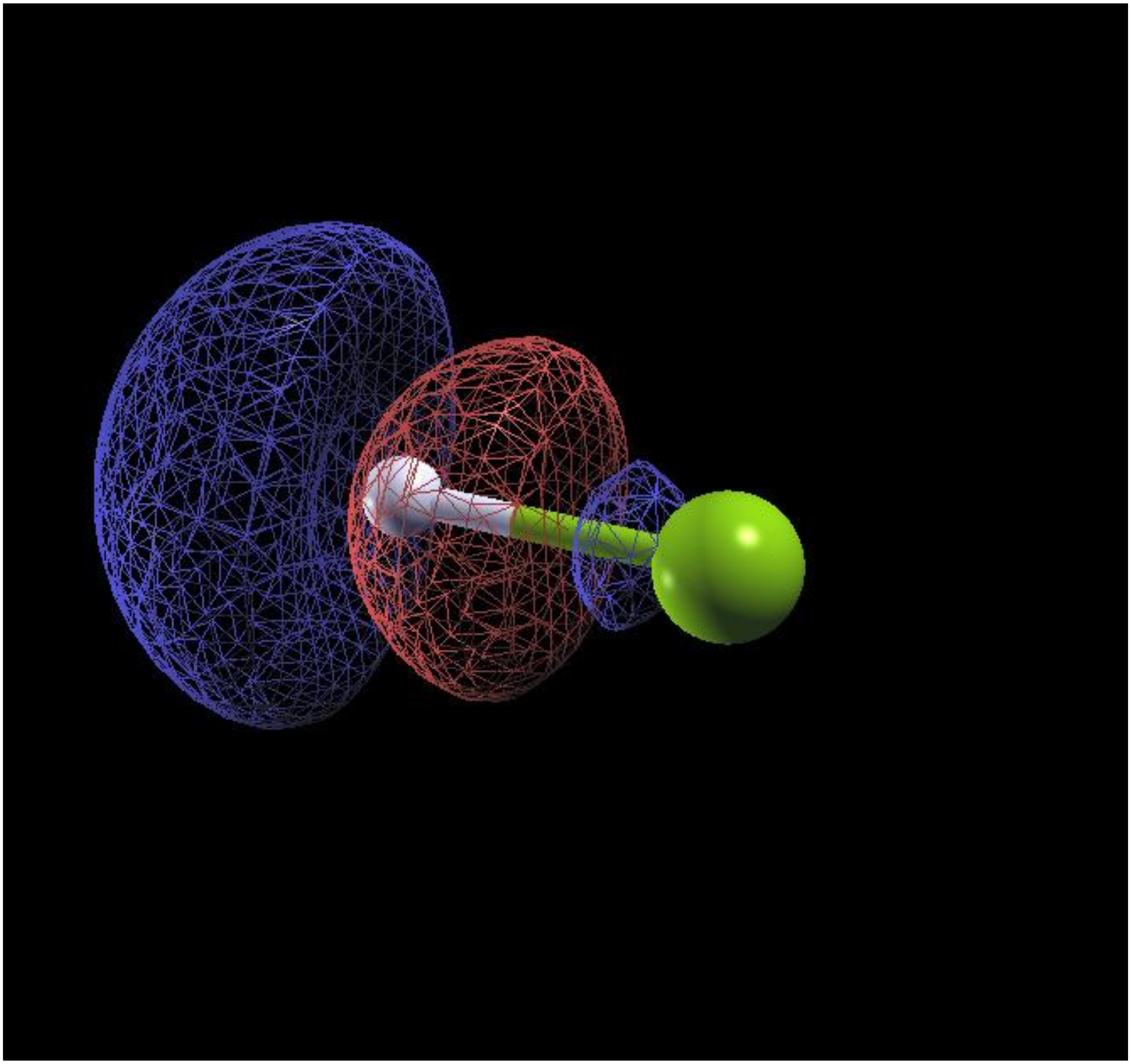

Fig. 2

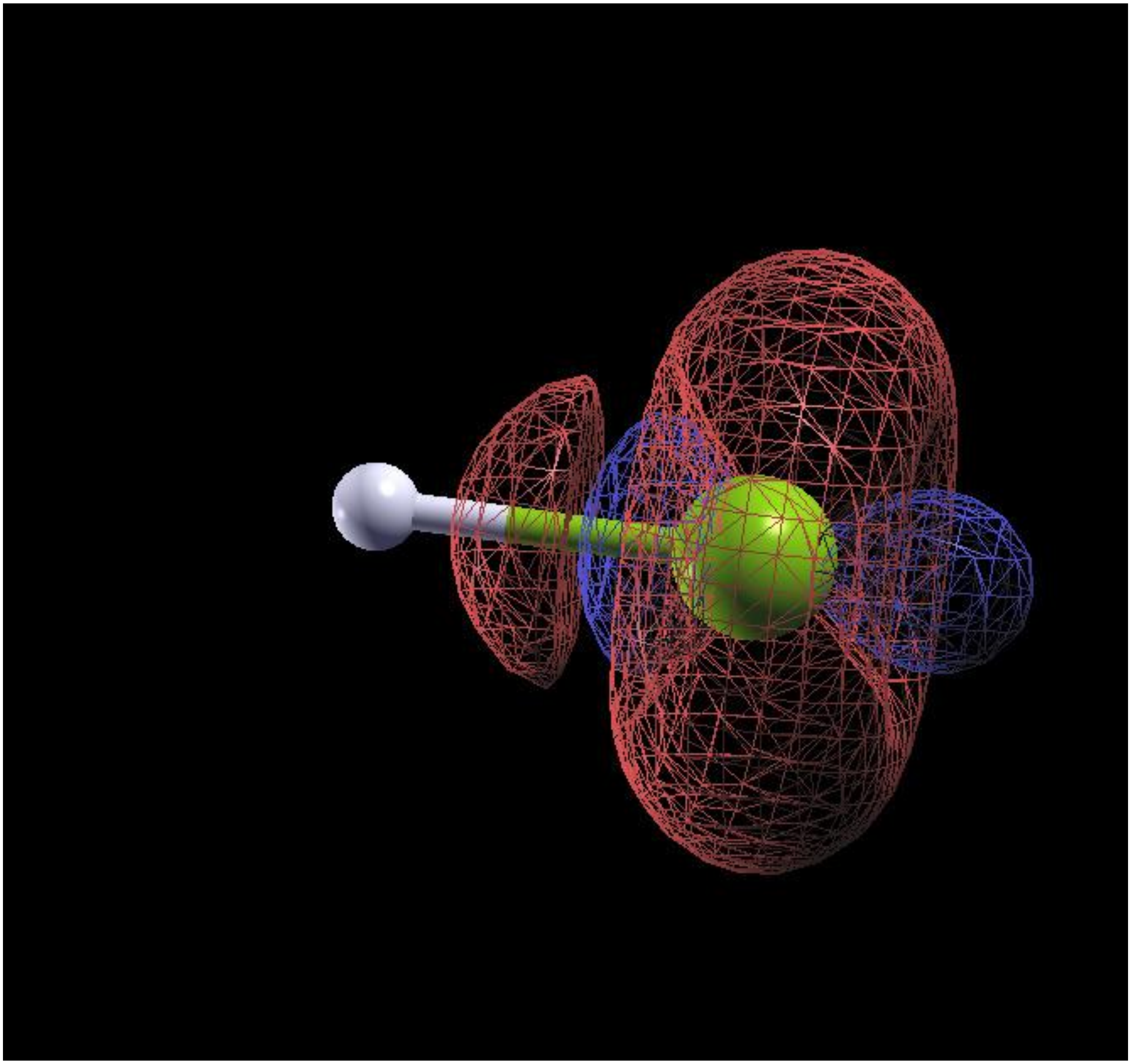

Fig. 3

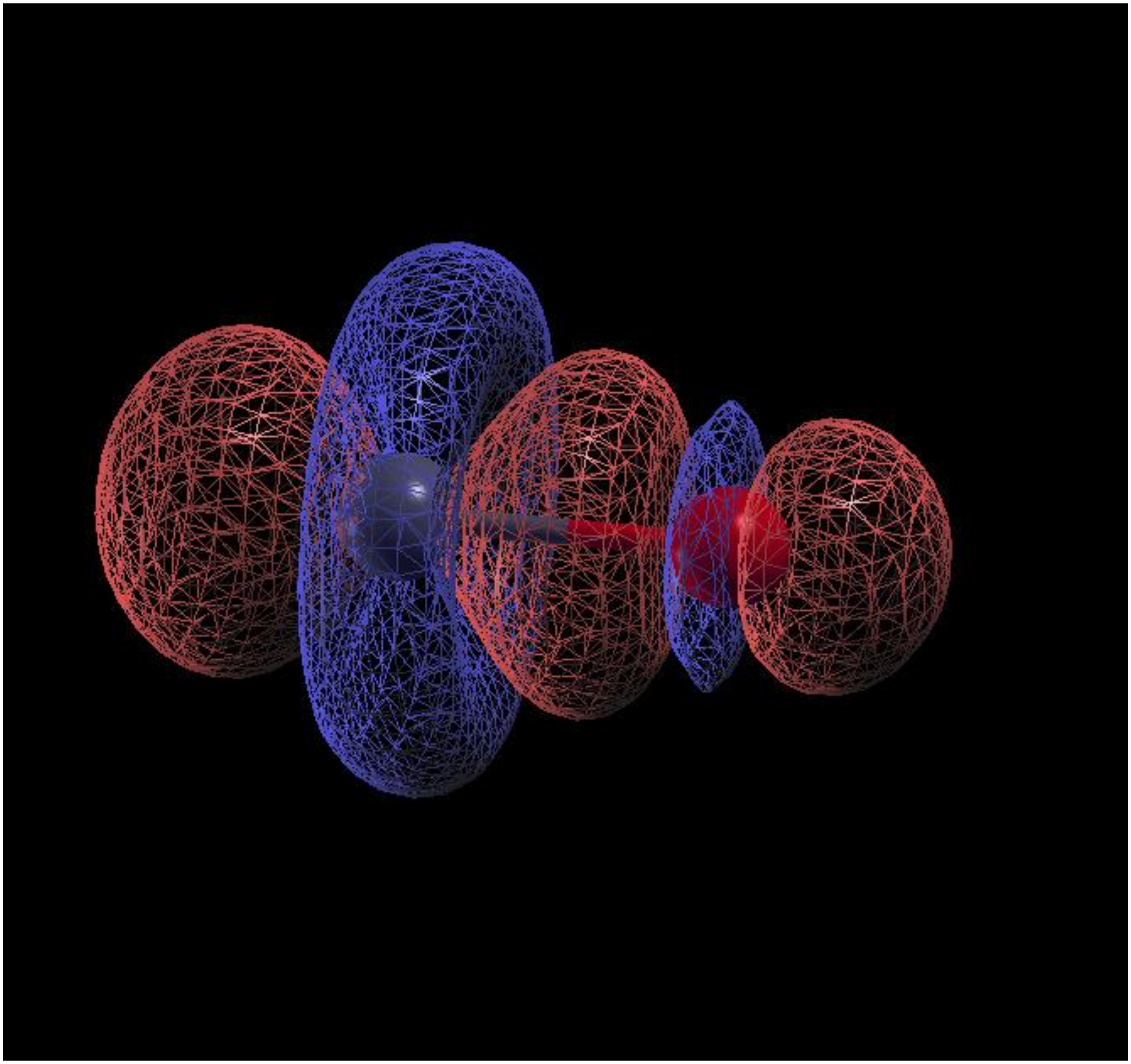

Fig. 4

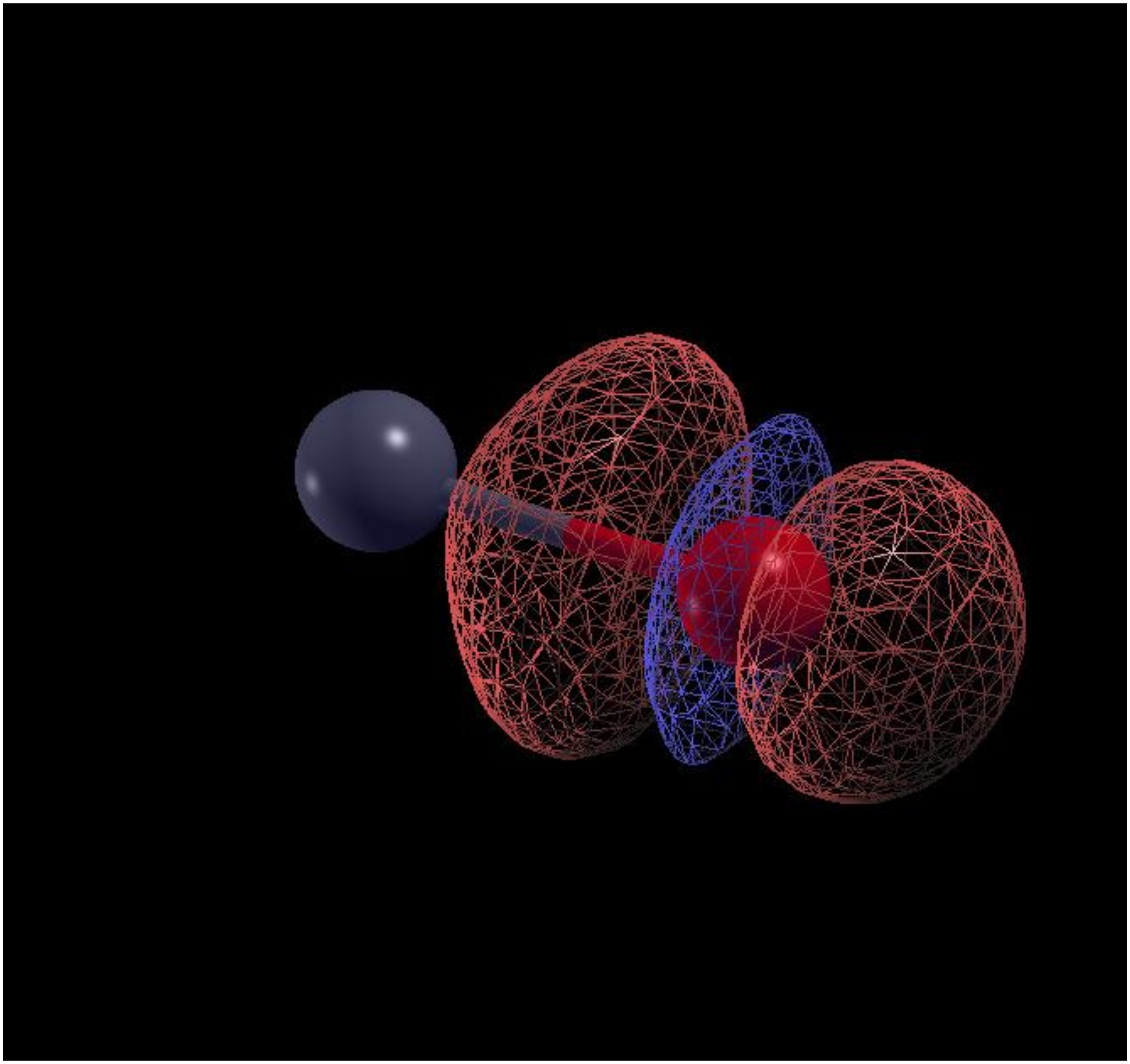

Fig. 5

Figure Captions.

Fig. 1. Differential charge density profile of HF at isovalues $\pm 0.01 \, {}^{e}/_{Å^3}$. The topography is drastically different from that of Bader surfaces that consists of two spheres conjoined at the middle. Red surface is electron rich, blue electron poor.

Fig. 2. Differential charge density profile partitioned to H atom following stockholder’s algorithm with a Gaussian function.

Fig. 3. Differential charge density profile partitioned to F atom following stockholder’s algorithm with a Gaussian function.

Fig. 4. Differential charge density profile of CO at isovalues $\pm 0.01 \, {}^{e}/_{Å^3}$.

Fig. 5. Differential charge density profile partitioned to F atom following stockholder’s algorithm with a Gaussian function. For smaller isovalues, the blue basin grows outward and completely wraps around the O atom, eventually making the O-partition close to having no net charge and no intrinsic electric dipole moment.